\documentclass[conference]{IEEEtran}
\usepackage[T1]{fontenc}
\usepackage{amsmath,amssymb,bm,cite,balance}
\usepackage{comment}
\usepackage{amsthm}
\usepackage{xcolor}
\usepackage{tikz}
\usetikzlibrary{arrows.meta,calc,positioning}
\newcommand{\vb}[1]{\bm{\mathrm{#1}}}
\newcommand{\CN}{\mathcal N_{\mathbb C}}
\newcommand{\ind}{\mathbf 1}

\newif\ifdraftplaceholders
\draftplaceholderstrue
\newtheorem{proposition}{Proposition}
\begin{document}
\title{Split to Assist: A Cross layer model for Inter-Cell Transmission Points in Massive MIMO Networks}
\author{%
\IEEEauthorblockN{Idriss Merah\IEEEauthorrefmark{1}\IEEEauthorrefmark{2},
Michel Kieffer\IEEEauthorrefmark{2},
Salah-Eddine Elayoubi\IEEEauthorrefmark{2}, Berna Sayrac\IEEEauthorrefmark{1}
and Thierry Clessienne\IEEEauthorrefmark{1}
}
\IEEEauthorblockA{\IEEEauthorrefmark{1} \small Orange Research, 92320 Ch\^atillon, France.
\IEEEauthorrefmark{2}Universit\'e Paris-Saclay, CentraleSup\'elec, CNRS, L2S,
91192 Gif-sur-Yvette, France}
\small E-mail:\small
\{idriss.merah,michel.kieffer,salah-edine.elayoubi\}@centralesupelec.fr,

\small\{idriss.merah,berna.sayrac,thierry.clessienne\}@orange.com
}
\AddToHookNext{shipout/foreground}{%
  \put(0,-24){\makebox[\paperwidth][c]{\normalfont\fontsize{9.5}{12}\selectfont\color{red}\textbf{Preprint.} This manuscript has been submitted to the 2027 IEEE International Conference on Communications (ICC)}}%
  \put(0,-36){\makebox[\paperwidth][c]{\normalfont\fontsize{9.5}{12}\selectfont\color{red}and is currently under peer review.}}%
}
\maketitle

\begin{abstract}
Cell-edge inter-cell transmission/reception points (I-TRPs) can relieve
base station (BS) congestion by offloading parts of cell-edge user traffic, but may create additional interference on shared spectrum. We develop a cross-layer
model for massive MIMO networks with BS/I-TRP file splitting.
Subfiles are served by parallel processor-sharing queues,
whose loads and transmission rates satisfy a PHY-MAC fixed-point.
A coupled Markov ON/OFF model captures activity dependence
through shared requests. We derive conditional-activity bounds
and effective user throughput bounds without
assuming independent subfile delays. We then formulate a
traffic-aware splitting problem to maximize the
fifth-percentile user throughput. Numerical results favor intermediate splitting,
with cell-edge throughput gains of up to $42\%$
over BS-only operation without compromising
average-user throughput.
\end{abstract}

\begin{IEEEkeywords}
Multiple Transmission Points, massive MIMO, traffic splitting,
processor sharing, load coupling.
\end{IEEEkeywords}

\section{Introduction}
\label{sec:Introduction}

Despite the large improvements in spectral efficiency due to Massive MIMO through array gains and spatially selective transmissions
\cite{Bjornson2017}, heavy traffic profiles may still induce user performance degradation due to congestion.
Low-power inter-cell transmission/reception points (I-TRPs) can relieve
base-station (BS) congestion by offloading part of the traffic near cell boundaries \cite{Andrews2014}. However, many engineering challenges are yet to be addressed for I-TRPs to deploy their full potential.  

A first challenge is related to traffic  allocation among transmitters. This problem arose since the early proposals of heterogeneous network designs with small cells, where user association has been shown to have a large influence on performance \cite{Singh2013}. However, a static user association is not adequate in heterogeneous settings, and a transmission could be split among several serving links. Proportional-fair
splitting and aggregation across heterogeneous links, accounting
for backhaul latency, were studied in \cite{Singh2016}.
More recently, Olaifa and Arifler \cite{Olaifa2023} examined elastic file splitting
through parallel processor-sharing (PS) queues with unequal
capacities. 

Another challenge arises when taking into consideration the dynamicity of traffic in a finite buffer setting. 
Slow transfers keep transmitters active longer, increasing
interference and delaying neighboring transfers. Theferfore, multiple transmission points, by increasing transfer rates, are expected to reduce such interference towards neighbors, but create self-interference. In a classical macro-only network, multicell flow models capture this interaction through PS queues
and correlated BS activity \cite{Bonald2004}, while load-coupling
equations describe network-wide resource requirements
\cite{Siomina2012}. File splitting further couples queue inputs
through simultaneous subfile arrivals and a common parent-file
size. Activity overlap can therefore differ from that predicted
by individual busy probabilities, affecting interference during
assisted transmissions.

\subsubsection*{Contribution}
Our objective in this work is to evaluate the impact of adding distributed TRPs on the user performance.
We develop a cross-layer PHY-MAC model for heterogeneous
massive MIMO with cell-edge I-TRPs. We consider a noncoherent joint-transmission
setting \cite{Tanbourgi2014} where a BS and I-TRPs deliver distinct
file portions to the same user equipment (UE). Decoding is performed separately
without coherent joint transmission (CJT) or successive interference
cancellation (SIC). This limits coordination, and is easier to implement in non-ideal backhaul settings.
 In this setting, the PHY layer determines the transmission rates that, coupled with traffic dynamics, determine the loads of different transmitters, which in turn govern interference (and hence the rates),
yielding a coupled PHY-MAC fixed-point problem. 

Our model is based on a novel coupled Processor Sharing (PS) queues system. We derive
conditional-activity bounds for the interference and user throughput without assuming independent subfile delays on the different transmission points. We then formulate an optimization problem that selects a global rate splitting parameter between macro BSs and I-TRPs.

\subsubsection*{Paper organization} Section~\ref{sec:SystemModel} presents the network transmission model, flow level traffic and multi-connectivity coupling.
Section~\ref{sec:QueueingModel} derives the queuing model, defines performance
metrics and optimizes the traffic allocation. Section~\ref{sec:Evaluation}
discusses numerical results and Section~\ref{sec:Conclusion} concludes the work.

\subsubsection*{Notations}
Scalars are plain and vectors bold; $\|\cdot\|_2$ is the
Euclidean norm; $|\cdot|$ denotes modulus, cardinality, or area. $\ind\{.\}$ is the indicator function and $\mathbb{E}[.]$ is the expectation operator.
\section{System Model}

\label{sec:SystemModel}


We consider a downlink (DL) network with I-TRPs deployed along cell boundary to
assist BSs through file splitting. We model association,
traffic, channels, scheduling, and coupled activity to
evaluate interference and transmission rates.
\subsection{Network Model and BS/I-TRP--UE Association}

\label{subsec:GeometryAssociation}

Consider a region $\mathcal S\subset\mathbb R^2$ where a set of BS is deployed. Their locations $\mathcal B=\{\vb x\}$ is a realization of a homogeneous
2D PPP $\Phi_{\mathrm b}$ of intensity $\lambda_{\mathrm{BS}}$.
The generic 2D location of a UE is $\vb{y} \in \mathbb{R}^2$ and the set of UE locations is $\mathcal{U}=\{\vb{y}\}$.

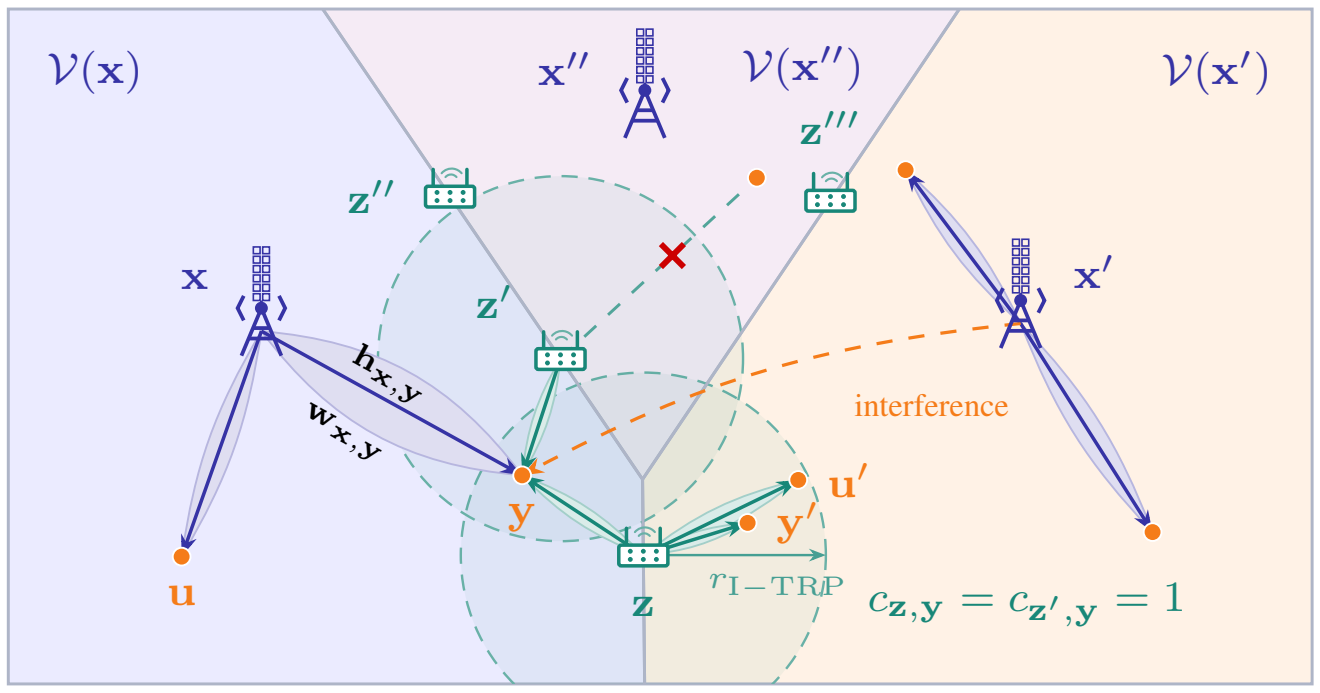
\begin{figure}[t]
\centering
\resizebox{0.99\columnwidth}{!}{%
\begin{tikzpicture}[x=1cm,y=1cm,font=\footnotesize,
  bslink/.style={draw=figBS,line width=.65pt,-{Stealth[length=1.4mm]}},
  aplink/.style={draw=figAP,line width=.65pt,-{Stealth[length=1.4mm]}},
  beam/.style={draw=figBS!36,fill=figBS!16,line width=.35pt},
  apbeam/.style={draw=figAP!40,fill=figAP!16,line width=.35pt},
  uep/.style={circle,fill=figUE,draw=white,line width=.35pt,
    inner sep=0pt,minimum size=3.3pt}]
\definecolor{figBS}{HTML}{3633A5}
\definecolor{figAP}{HTML}{188778}
\definecolor{figUE}{HTML}{F57C19}
\definecolor{figEdge}{HTML}{AEB5C7}
\path[fill=blue!8] (0,0)--(4.1485,0)--(4.1350,1.3338)
  --(2.05,4.4)--(0,4.4)--cycle;
\path[fill=orange!10] (4.1350,1.3338)--(4.1485,0)--(8.5,0)
  --(8.5,4.4)--(6.2,4.4)--cycle;
\path[fill=violet!8] (4.1350,1.3338)--(6.2,4.4)--(2.05,4.4)--cycle;
\draw[figEdge,line width=.55pt] (0,0) rectangle (8.5,4.4);
\draw[figEdge,line width=.55pt] (4.1485,0)--(4.1350,1.3338)
  --(2.05,4.4);
\draw[figEdge,line width=.55pt] (4.1350,1.3338)--(6.2,4.4);
\node[text=figBS,anchor=north west] at (.13,4.25) {$\mathcal V(\vb x)$};
\node[text=figBS,anchor=north east] at (8.36,4.25) {$\mathcal V(\vb x')$};
\coordinate (x) at (1.65,2.30);
\coordinate (xp) at (6.60,2.35);
\coordinate (xpp) at (4.15,4.00);
\coordinate (xppglyph) at (4.15,3.72);
\node[text=figBS,anchor=north] at (5.18,4.28) {$\mathcal V(\vb x'')$};
\coordinate (z) at (4.140, .84);
\coordinate (zp) at (3.60,2.1206);
\coordinate (zpp) at (2.88,3.17941176);
\coordinate (zppp) at (5.36,3.15272727);
\coordinate (yp) at (4.82,1.05);
\coordinate (y) at (3.35,1.36);
\coordinate (u) at (1.13,.83);
\coordinate (v) at (5.15,1.33);
\coordinate (up) at (7.46,.99);
\coordinate (vp) at (5.85,3.35);
\coordinate (vpp) at (4.88,3.30);
\begin{scope}
  \clip (0,0) rectangle (8.5,4.4);
  \foreach \loc in {z,zp}{
    \fill[figAP,opacity=.055] (\loc) circle[radius=1.19];
    \draw[figAP!65,densely dashed,line width=.45pt]
      (\loc) circle[radius=1.19];}
\end{scope}
\draw[figEdge,line width=.55pt] (4.1485,0)--(4.1350,1.3338)
  --(2.05,4.4);
\draw[figEdge,line width=.55pt] (4.1350,1.3338)--(6.2,4.4);
\draw[figAP!80,line width=.45pt,-{Stealth[length=1.1mm]}]
  (z)--++(1.19,0) node[pos=.74,below=1.0mm,inner sep=.4pt,font=\fontsize{6}{7}\selectfont]
  {$r_{\mathrm{I-TRP}}$};
\foreach \from/\to in {x/u,xp/up,xp/vp}{
  \path[beam] (\from) to[bend left=11] (\to)
    to[bend left=11] (\from)--cycle;}
\path[beam] (x) to[bend left=24] (y)
  to[bend left=24] (x)--cycle;
\foreach \from/\to in {z/y,z/v,z/yp,zp/y}{
  \path[apbeam] (\from) to[bend left=12] (\to)
    to[bend left=12] (\from)--cycle;}
\draw[bslink] (x)--(y) node[pos=.45,sloped,above=.15mm,
  inner sep=.35pt,font=\fontsize{6}{7}\selectfont] {$\vb h_{\vb x,\vb y}$};
\path (x)--(y) node[pos=.41,sloped,below=2.3mm,inner sep=.35pt,font=\fontsize{6}{7}\selectfont]
  {$\vb w_{\vb x,\vb y}$};
\draw[bslink] (x)--(u);
\draw[bslink] (xp)--(up);
\draw[bslink] (xp)--(vp);
\draw[aplink] (z)--(y);
\draw[aplink] (z)--(v);
\draw[aplink] (z)--(yp);
\draw[aplink] (zp)--(y);
\draw[figAP!75,dashed,line width=.55pt]
  (zp)--(vpp);
\coordinate (reject) at ($(zp)!.57!(vpp)$);
\draw[red!80!black,line width=1.1pt]
  ($(reject)+(-.075,-.075)$)--($(reject)+(.075,.075)$)
  ($(reject)+(-.075,.075)$)--($(reject)+(.075,-.075)$);
\draw[figUE,dashed,line width=.6pt,-{Stealth[length=1.4mm]}]
  (xp) to[bend right=11] (y);
\node[text=figUE,font=\fontsize{6}{7}\selectfont,inner sep=.3pt]
  at (6.02,1.82) {interference};
\foreach \loc in {x,xp,xppglyph}{
  \begin{scope}[shift={(\loc)},draw=figBS,line width=.7pt]
    \fill[figBS] (0,.15) circle (.042);
    \draw (-.13,-.16)--(0,.15)--(.13,-.16);
    \draw (-.083,-.048)--(.083,-.048);
    \draw (-.053,.02)--(.053,.02);
    \draw (-.115,.07)--(-.155,.15)--(-.115,.23);
    \draw (.115,.07)--(.155,.15)--(.115,.23);
  \end{scope}}
\node[text=figBS,left=2.2mm,yshift=3.4mm] at (x) {$\vb x$};
\node[text=figBS,right=2.2mm,yshift=3.4mm] at (xp) {$\vb x'$};
\node[text=figBS,left=2.2mm,yshift=2.9mm] at (xppglyph) {$\vb x''$};
\foreach \loc in {x,xp,xppglyph}{
  \begin{scope}[shift={(\loc)},draw=figBS,fill=figBS!5,line width=.3pt]
    \draw[line width=.5pt] (0,.15)--(0,.20);
    \foreach \a in {0,1}{\foreach \b in {0,1,2,3,4,5}{
      \path[draw] (-.0525+.061*\a,.20+.061*\b)
        rectangle ++(.044,.044);}}
  \end{scope}}
\foreach \loc in {z,zp,zpp,zppp}{
  \begin{scope}[shift={(\loc)},draw=figAP,line width=.65pt]
    \draw[line cap=round] (-.11,.065)--(-.11,.175);
    \draw[line cap=round] (.11,.065)--(.11,.175);
    \filldraw[fill=white,rounded corners=.45pt]
      (-.16,-.070) rectangle (.16,.065);
    \foreach \a in {-.085,0,.085}{\foreach \b in {-.028,.025}{
      \fill[figAP] (\a,\b) circle (.016);}}
    \draw[figAP!65,line width=.4pt,line cap=round]
      (-.030,.125) arc[start angle=140,end angle=40,radius=.047];
    \draw[figAP!65,line width=.4pt,line cap=round]
      (-.055,.150) arc[start angle=140,end angle=40,radius=.085];
  \end{scope}}
\node[text=figAP,below=1.5mm] at (z) {$\vb z$};
\node[text=figAP,anchor=south east,xshift=-1.8mm,yshift=1.4mm]
  at (zp) {$\vb z'$};
\node[text=figAP,left=2.2mm] at (zpp) {$\vb z''$};
\node[text=figAP,anchor=south,yshift=2.4mm] at (zppp) {$\vb z'''$};
\node[uep,label={[text=figUE]right:$\vb y'$}] at (yp) {};
\node[uep,label={[text=figUE]below:$\vb y$}] at (y) {};
\node[uep,label={[text=figUE]below:$\vb u$}] at (u) {};
\node[uep,label={[text=figUE]right:$\vb u'$}] at (v) {};
\node[uep] at (up) {};
\node[uep] at (vp) {};
\node[uep] at (vpp) {};
\node[text=figAP,anchor=south west] at (5.48,.25)
  {$c_{\vb z,\vb y}=c_{\vb z',\vb y}=1$};
\end{tikzpicture}%
}
\caption{BS/I-TRP network with I-TRPs on shared Voronoi
edges, serving UEs in either adjacent cell.
UE $\vb y$ receives separate subfiles}
\label{fig:NetworkSystem}
\end{figure}

We consider a nearest-BS association for UEs (Voronoi tessellation) in which a BS $\vb x\in\mathcal{B}$ has the serving cell 
\begin{equation}
\mathcal V(\vb x)=\{\vb y\in\mathcal S:
\|\vb x-\vb y\|_2\leq\|\vb x'-\vb y\|_2,\
\forall\vb x'\in\mathcal B\}.
\label{eq:BSAssociationRegion}
\end{equation}
On the shared cell edges
$\mathcal L_\mathcal{B}=\bigcup_{\vb{x'},\vb x\ne\vb x'\in\mathcal{B}}
(\mathcal V(\vb x)\cap\mathcal V( \vb{x'}))$, the set of I-TRP locations $\mathcal A =\{\vb z \}$  is assumed to be a realization of a 1D homogeneous PPP $\Phi_\mathrm{a}$ conditioned on $\mathcal{B}$,
with intensity $\lambda_{\mathrm{I-TRP}}$, where $\vb{z} \in \mathbb{R}^2$ is the 2D location of a generic I-TRP.  I-TRP association is described by the bipartite association graph $\mathcal G=(\mathcal A,\mathcal{U},\mathcal E)$ and biadjacency matrix $\vb C_{\mathcal G}{=}[c_{\vb z,\vb y}]$, with 
\begin{equation}
c_{\vb z,\vb y}=
\ind{\{\|\vb z-\vb y\|_2\leq r_{\mathrm{I-TRP}}\}}, \forall \vb z\in\mathcal{A}, \forall \vb y\in \mathcal{U},
\label{eq:APAdmission}
\end{equation}
where $r_{\text{I-TRP}}$ is the coverage radius of the I-TRP.
I-TRPs may assist BSs in adjacent cells, and several I-TRPs may serve
one UE, see Fig.~\ref{fig:NetworkSystem}.
These associations constrain the traffic allocation as detailed in Section~\ref{Ssec:TrafficModel}.
The service region for BS $\vb x$ is $\mathcal R(\vb x)=\mathcal V(\vb x)$, and the service region for I-TRP $\vb z$, is $\mathcal R(\vb z)$, the disk of center $\vb z$ and radius $r_{\mathrm{I-TRP}}$ .

The set of transmitters is $\mathcal T=\mathcal B\cup\mathcal A$. Transmitter $\vb s\in\mathcal{T}$ is equipped with a uniform planar array (UPA) of $M_{\vb s}$ antenna elements. We consider that UEs have a single receive antenna.

The 3D locations of BSs, I-TRPs, and UEs are
$\vb x^{\mathrm{3D}}{=}[\vb x^{\mathsf T},h_\mathrm{BS}]^{\mathsf T}$, $\vb z^{\mathrm{3D}}{=}[\vb z^{\mathsf T},h_\mathrm{I-TRP}]^{\mathsf T}$,
and $\vb y^{\mathrm{3D}}{=}[\vb y^{\mathsf T},h_{\mathrm{UE}}]^{\mathsf T}$.

\subsection{Flow-Level Traffic and Multi-Connectivity}
\label{Ssec:TrafficModel}

Each download request from a UE requires a file of random size $F$, whose delivery duration depends on the throughput offered by the network (calculated in
Section~\ref{subsec:PeakRates}). File sizes
are i.i.d., independent of request times and locations, with mean
$\overline F$ [bits].
Requests form a space-time PPP
$\Phi_{\mathrm d}=\{(\vb y_k,t_k)\}$, independent of
BS and I-TRP locations, with intensity
$\lambda_{\mathrm d}
=\lambda_{\mathrm{UE}}\lambda_{\mathrm{files/UE}}$
[files/s/m$^2$], where $\lambda_{\mathrm{UE}}$ is the UE
density and $\lambda_{\mathrm{files/UE}}$ the request
frequency per UE, the traffic demand density is $\rho_{\mathrm{d}}{=}\lambda_\mathrm{d}\overline{F}$ [bits/s/m$^2$].
Requests in $\mathcal S$ arrive uniformly in space
at rate $\lambda_{\mathrm d}|\mathcal S|$ and represent a traffic volume $\rho_{\mathrm{d}}|\mathcal{S}|$
\cite{Blaszczyszyn2014Throughput}. 

For a UE at $\vb y\in\mathcal R(\vb x)$, the eligible
transmitters are
$\mathcal T_{\vb y}=\{\vb x\}\cup
\{\vb z\in\mathcal A:c_{\vb z,\vb y}=1\}$.
Following the multi-connectivity schemes in
\cite{Olaifa2023,Mukherjee2014}, its file is split into
subfiles of sizes $F_{\vb s,\vb y}=\beta_{\vb s,\vb y}F$,
with
\begin{equation}
\beta_{\vb s,\vb y}\geq0,\qquad
\sum_{\vb s\in\mathcal T_{\vb y}}\beta_{\vb s,\vb y}=1,
\label{eq:FileSplittingFractions}
\end{equation}
and $\beta_{\vb s,\vb y}=0$ outside $\mathcal T_{\vb y}$.
Without I-TRP assistance, the BS delivers the entire file.

\begin{figure}[t]
\centering
\resizebox{0.9\columnwidth}{!}{%
\begin{tikzpicture}[x=1cm,y=1cm,font=\footnotesize,
  stream/.style={line width=.65pt,-{Stealth[length=1.3mm]}},
  qbox/.style={draw,line width=.45pt,minimum width=1.08cm,
    minimum height=.40cm,inner sep=1pt},
  tinyfile/.style={draw,line width=.35pt,minimum width=.055cm,
    minimum height=.17cm,inner sep=0pt}]
\definecolor{figBS}{HTML}{3633A5}
\definecolor{figAP}{HTML}{188778}
\definecolor{figUE}{HTML}{F57C19}
\node[draw=figBS,fill=figBS!4,line width=.55pt,
  minimum width=.68cm,minimum height=.71cm,align=center,
  text=figBS] (f) at (.42,1.16) {$F_{\vb y}$};
\node[anchor=south,text=black!60] at (.42,1.62) {file};
\coordinate (split) at (1.18,1.16);
\draw[stream,figBS] (f.east)--(split);
\fill[figBS] (split) circle (.035);
\foreach \row/\loc/\col in {2.12/x/figBS,1.16/z/figAP,.20/z'/figAP}{
  \draw[stream,\col] (split) -- (1.49,\row)--(3.46,\row)
    node[pos=.43,above=.65mm,inner sep=0pt,text=\col]
    {$\beta_{\vb \loc,\vb y}F_{\vb y}$};
  \node[qbox,draw=\col,fill=\col!3] (q\loc) at (4.00,\row) {};
  \foreach \off in {-.22,0,.22}{
    \node[tinyfile,draw=\col,fill=\col!13] at (4+\off,\row) {};}
  \node[anchor=south,inner sep=0pt,text=\col] at (4.00,\row+.28)
    {$\vb \loc$ queue};
  \draw[stream,\col] (4.55,\row)--(5.92,\row)
    node[pos=.48,above=.75mm,inner sep=0pt,text=\col]
    {$T_{\vb \loc,\vb y}$};
  \draw[stream,\col] (5.92,\row)--(6.62,1.16);
}
\node[circle,fill=figUE,draw=white,line width=.4pt,
  inner sep=0pt,minimum size=3.9pt] (ue) at (6.68,1.16) {};
\node[text=figUE,anchor=south] at (6.68,1.78) {UE $\vb y$};
\node[anchor=west,align=left,inner sep=0pt] at (6.75,1.17)
  {$T_{\vb y}{=}\max\limits_{\vb s:\beta_{\vb s,\vb y}>0}$
   $\hfill T_{\vb s,\vb y}$};
\node[anchor=north,align=center,inner sep=0pt,text=black!65]
  at (3.54,-.12)
  { $\sum_{\vb s\in\mathcal T_{\vb y}}\beta_{\vb s,\vb y}=1$.};
\end{tikzpicture}%
}
\vspace{-0.3cm}
\caption{Colocated virtual UEs represent the positive-fraction
links of a physical UE. Subfiles of sizes
$\beta_{\vb s,\vb y}F$ enter their respective queues simultaneously; the file
completes after the last delivery.}
\label{fig:VirtualSplitting}
\end{figure}
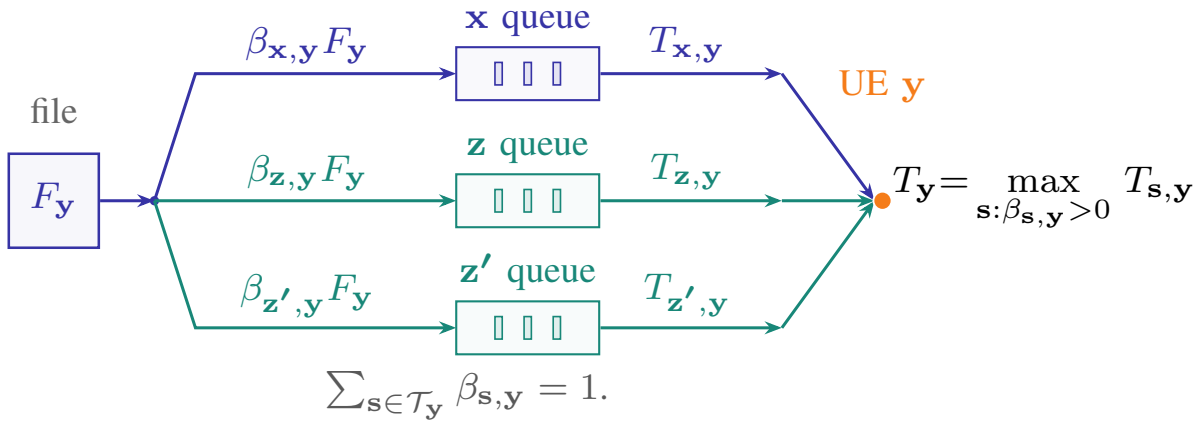

For queuing, each physical UE is represented by one
virtual UE per positive-fraction link, whose subfile is
buffered at the corresponding transmitter
(see Fig.~\ref{fig:VirtualSplitting}).
Simultaneous arrivals and the common parent size $F$
couple the queue inputs, although subfile deliveries
may finish at different times.
\subsection{Channel Model}
\label{Ssec:ChannelModel}

BS and I-TRP experience different propagation conditions
\cite{3GPP38901}, leading to link-dependent attenuation and fading that shape
beamforming gains and interference \cite{Bjornson2017}.

\subsubsection{Large scale fading}  For simplicity, we consider a single flat-fading subcarrier. Let
$
\vb{r}_{\vb{s},\vb{y}}
=
\vb{s}^{\mathrm{3D}}
-
\vb{y}^{\mathrm{3D}}
$ denote the relative vector between transmitter $\vb{s}$ and UE $\vb{y}$, the channel for each serving or interfering link is modeled as
\begin{equation}
\vb h_{\vb s,\vb y}
=\sqrt{\ell_{\vb s,\vb y}\chi_{\vb s,\vb y}}\,
\widetilde{\vb h}_{\vb s,\vb y}
\in\mathbb C^{M_{\vb s}},
\label{eq:Channel}
\end{equation}
where $\ell_{\vb s,\vb y}$ is the pathloss coefficient,
$\chi_{\vb s,\vb y}$ denotes the shadow fading coefficient, and $\widetilde{\vb h}_{\vb s,\vb y} \in \mathbb{C}^{M_{\vb{s}}}$ is the small scale fading vector. The pathloss coefficient is expressed as
\begin{equation}
   \ell_{\vb s,\vb y} =\ell(||\vb{r}_{\vb{s,y}}||_2), \qquad \ell(r)=\Upsilon_{\vb{s}}(f_\text{c})\min(1,r^{-\nu})
\end{equation}
where $\nu>2$ is the pathloss exponent and $\Upsilon(f_\text{c})$ is the reference attenuation at the carrier frequency $f_\text{c}$. The shadow fading coefficient is modeled as $\chi_{\vb{s,y}} \sim  
\operatorname{Log}\mathcal N
(0,\sigma^2_{\mathrm{SF}})$ and is spatially correlated. Large-scale fading is assumed to be
constant for a given BS PPP realization $\mathcal{B}$.

\subsubsection{Small-Scale fading}

Fast fading comprises a line-of-sight (LoS) component and
scattered rays
\cite{3GPP38901,Bjornson2017}. For departure azimuth $\theta$ and elevation $\varphi$,
the UPA response vector is
\begin{equation}
\begin{aligned}
\vb b_{\vb s}(\theta,\varphi)
&=[
e^{\mathrm j\vb k(\theta,\varphi)^{\mathsf T}\vb p_{\vb s,0}},
\dots, 
e^{\mathrm j\vb k(\theta,\varphi)^{\mathsf T}
\vb p_{\vb s,M_{\vb s}-1}}
]^T,
\\ \vb k(\theta,\varphi)
&=\frac{2\pi}{\lambda_{\mathrm c}}
[\cos\theta\cos\varphi,\sin\theta\cos\varphi,
\sin\varphi]^{\mathsf T},
\end{aligned}
\label{eq:ArrayResponse}
\end{equation}
Here $\lambda_{\mathrm c}{=}c/f_{\mathrm c}$ is the wavelength,
$c$ is the light velocity, $\mathrm{j}^2{=}-1$, and $\vb p_{\vb s,m}$ is the position of antenna
$m$ relative to the reference, including array orientation.
%
The fast-fading channel is
\begin{equation}
\begin{split}
\widetilde{\vb h}_{\vb s,\vb y}
{=}
\sqrt{\frac{K_{\mathrm R}^{(\vb s,\vb y)}}
{K_{\mathrm R}^{(\vb s,\vb y)}{+}1}}\,
\overline{\vb h}_{\vb s,\vb y}
{+}
\sqrt{\frac{1}{K_{\mathrm R}^{(\vb s,\vb y)}{+}1}}
\sum_{p=1}^{L_{P}}\hspace{-0.05cm}
\alpha_{\vb s,\vb y}^{(p)}
\vb{b}_{\vb s}(\theta_{\vb s,\vb y}^{(p)},
\varphi_{\vb s,\vb y}^{(p)}),
\end{split}
\label{eq:FiniteRayChannel}
\end{equation}
where $K_{\mathrm R}^{(\vb s,\vb y)}\geq0$ is the
Rician factor and the LoS component is
$
\overline{\vb h}_{\vb s,\vb y}
=
\vb{b}_{\vb s}(\overline\theta_{\vb s,\vb y},
\overline \varphi_{\vb s,\vb y})
e^{\mathrm j\vartheta_{0}},
$ and $\overline\theta_{\vb s,\vb y}$ and
$\overline \varphi_{\vb s,\vb y}$ are the geometric LoS
departure angles, and the random phase
$\vartheta_{0}\sim\operatorname{Unif}[0,2\pi)$. $L_P$ is the number of scattering paths, for the $p$-th path, $\alpha^{(p)}_{\vb{s,y}}$  are i.i.d. zero mean reflection gains satisfying
$\sum_p\mathbb E[|\alpha_{\vb s,\vb y}^{(p)}|^2]{=}1$, and the random scattering angles $\{ \theta_{\vb s,\vb y}^{(p)},
\varphi_{\vb s,\vb y}^{(p)}\}$ are
i.i.d. around the nominal LoS direction $\{\theta_{\vb{s},\vb{y}},\varphi_{\vb{s},\vb{y}}\}$ with spreads
$\sigma_{\theta,\vb s}$ and
$\sigma_{\varphi,\vb s}$.  

\subsection{Scheduling and Transmitter Activity}
\label{subsec:SchedulingActivity}
Let $N^{(\vb s)}$ be the number of ongoing transfers at transmitter $\vb s$.
Transmitter $\vb s$ is active as long as its buffer is nonempty. This event is represented by the indicator
\begin{equation}
\delta^{(\vb s)}=\ind{\{N^{(\vb s)}>0\}}.
\label{eq:ActivityIndicator}
\end{equation}
In steady state, the queue-count probability mass function (pmf)  is defined as
\begin{equation}
\pi_n^{(\vb s)}\triangleq
\mathbb P(N^{(\vb s)}=n),\qquad n\geq0,
\label{eq:StationaryQueueProbabilities}
\end{equation}
and will be evaluated using queuing theory in Section \ref{subsec:QueuePerformance}. Since $\pi_0^{(\vb s)}$ is the probability that the
queue is empty, the mean transmitter activity is
\begin{equation}
\Theta^{(\vb s)}
=\mathbb E[\delta^{(\vb s)}]
=\mathbb P(N^{(\vb s)}>0)
=1-\pi_0^{(\vb s)},
\label{eq:activity}
\end{equation}
 which equals the steady-state PS queue load
as shown in Section~\ref{sec:QueueingModel}.
\subsection{Interference Coupling Due to Multi-Connectivity}

While interference
couples service rates in pure macro BS networks \cite{Bonald2004}, shared transmissions at cell edge couple queue inputs.
For interference evaluation, we use a coupled Markov
ON/OFF model \cite{Marvi2019OnOff}, where a new
Poisson request initiates activity in all serving transmission points, which then deactivate through independent busy-to-idle transitions at rates chosen to match the PS busy probabilities
(see Section~\ref{sec:QueueingModel}).
We define the conditional activity probability
\begin{equation}
a_{\vb s'\mid\vb s}
=\mathbb P(\delta^{(\vb s')}=1\mid\delta^{(\vb s)}=1),
\qquad\vb s'\neq\vb s,
\label{eq:ConditionalTransmitterActivity}
\end{equation}
as the fraction of busy time for $\vb s$ during which
$\vb s'$ is also active. Let $\mathcal T_{\vb y}^{+}
=\{\vb s\in\mathcal T_{\vb y}:\beta_{\vb s,\vb y}>0\}$
be the set of transmitters assigned a positive file fraction for UE $\vb y$.
\begin{proposition}
The conditional activity of co-serving transmitters $\vb s \in \mathcal{T}^{+}_{\vb y}$ and $\vb s' \in \mathcal{T}^{+}_{\vb y}$, $\vb s \neq \vb s'$, can be enclosed as
\begin{equation}
\underbrace{
\frac{[\Theta^{(\vb s')}]^2(1-\Theta^{(\vb s)})}
{\Theta^{(\vb s')}(1-\Theta^{(\vb s)})+2\Theta^{(\vb s)}}
}_{\displaystyle a^{-}_{\vb s'\mid\vb s}(\vb\Theta)}
\leq a_{\vb s'\mid\vb s}
\leq
\underbrace{U_t(\vb\Theta)}
_{\displaystyle a^{+}_{\vb s'\mid\vb s}(\vb\Theta)},
\label{eq:ConditionalActivityBounds}
\end{equation}
where $t{=}\Lambda_{\vb s'}/\Lambda_{\vb s}$ and
$\Lambda_{\vb s}$ is the total subfile arrival rate for $\vb{s}$.
\end{proposition}
\begin{proof}
    See Appendix~\ref{app:ConditionalActivityBound}.
\end{proof} For comparison, we also evaluate the
\emph{marginal-activity approximation} 
\begin{equation} 
a^{\mathrm{ind}}_{\vb s'\mid\vb s}
=\Theta^{(\vb s')}.
\label{eq:CoServingMarginalActivity}
\end{equation}
This neglects activity dependence between
co-serving transmitters while retaining only their individual
busy probabilities.

For the remaining interference terms, we assume
independent activities and use their mean values,
as in \cite{Merah2026Pruning}:
\begin{equation}
a_{\vb s'\mid\vb s}=\Theta^{(\vb s')},
\qquad\vb s'\notin\mathcal T_{\vb y}^{+}.
\label{eq:NonServingActivity}
\end{equation}

\subsection{Interference and Ergodic Transmission Rates}
\label{subsec:PeakRates}

We examine the received signal at a location $\vb y$
scheduled by $\vb s \in \mathcal{T}_{\vb{y}}$. BSs and I-TRPs reuse
the same bandwidth $W$, \emph{i.e.}, concurrent transmissions
interfere. The transmitted signal is
\begin{equation}
\vb v_{\vb s}
=\sqrt{P_{\vb s}}\,\vb w_{\vb s,\vb y}d_{\vb s,\vb y},
\qquad\|\vb w_{\vb s,\vb y}\|_2=1.
\label{eq:TransmitSignal}
\end{equation}
Here, $P_{\vb s}$ is the total transmit power and
$\vb w_{\vb s,\vb y}\in\mathbb C^{M_{\vb s}}$
is the precoding vector computed from the available channel state information (CSI).
The data symbols are i.i.d. across streams and channel
uses, with $\mathbb E[|d_{\vb s,\vb y}|^2]=1$.
The received signal is
\begin{equation}
\zeta_{\vb y}
=\vb h_{\vb s,\vb y}^{\mathsf H}\vb v_{\vb s}
+\sum_{\vb s'\in\mathcal T\setminus\{\vb s\}} \hspace{-0.3cm}
\sqrt{\delta^{(\vb s')}}\,
\vb h_{\vb s',\vb y}^{\mathsf H}\vb v_{\vb s'}
+e_{\vb y},
\label{eq:ReceivedSignal}
\end{equation}
where $e_{\vb y}\sim\CN(0,\sigma^2)$ is complex Gaussian.
UE $\vb y$ tracks its serving channels and decodes
subfiles separately, treating other signals as
interference.

Let $\vb Y_{\vb s'}$ be the UE location scheduled by
$\vb s'$. Conditionally on $\vb Y_{\vb s'}=\vb y'$,
the symbol-averaged interference at $\vb y$ is
\begin{equation}
\mathcal I_{\vb s'\mid\vb{y}'}(\vb y)
=P_{\vb s'}\left|
\vb h_{\vb s',\vb y}^{\mathsf H}
\vb w_{\vb s',\vb{y}'}\right|^2.
\label{eq:ActiveInterferencePower}
\end{equation}
If $\vb y'=\vb y$, the simultaneous subfile from
$\vb s'$ interferes with decoding the subfile from $\vb s$. For each interferer $\vb{s'}$, $\vb Y_{\vb s'}$ is sampled uniformly
over $\mathcal R(\vb s')$, independently of activity.
These locations are gathered in
$\vb Y'{=}(\vb Y_{\vb s'})_{
\vb s'\in\mathcal T\setminus\{\vb s\}}$.

Consider $\vb\Theta=[\Theta^{(\vb s')}]_{\vb s'{\in}\mathcal T \setminus \mathcal{T}^{+}_{\vb{y}}}$
and $\vb {a}^{(\vb s)}=[a_{\vb{s'\mid \vb{s}}}]_{\vb{s'}{\in} \mathcal{T}^{+}_{\vb{y}}\setminus\{\vb{s}\}}$. The components of $\vb {a}^{(\vb s)}$ can be
enclosed by \eqref{eq:ConditionalActivityBounds}
or approximated using \eqref{eq:CoServingMarginalActivity}. For fixed channel and scheduled-location draws,
averaging over interferers activity while $\vb s$ is active gives the average received interference at $\vb{y}$
\begin{align}
\overline{\mathcal I}_{\vb s}
(\vb y\mid\vb Y',\vb\Theta,\vb {a}^{(\vb s)})
=&\mathbb E_\delta\!\left[
\sum_{\vb s'\in\mathcal T\setminus\{\vb s\}}
\hspace{-0.3cm}\delta^{(\vb s')}
\mathcal I_{\vb s'\mid\vb Y_{\vb s'}}(\vb y)
\,\middle|\,\delta^{(\vb s)}=1\right]\nonumber\\
&\hspace{-2.5cm}{=}\sum_{\vb s'\in\mathcal T\setminus\mathcal T_{\vb y}^{+}}  \hspace{-0.3cm}
\Theta^{(\vb s')}
\mathcal I_{\vb s'\mid\vb Y_{\vb s'}}(\vb y)
+\hspace{-0.32cm}\sum_{\vb s'\in\mathcal T_{\vb y}^{+}\setminus\{\vb s\}}  \hspace{-0.35cm}
a_{\vb s'\mid\vb s}
\mathcal I_{\vb s'\mid\vb Y_{\vb s'}}(\vb y). \label{eq:ActivityAveragedInterference}
\end{align}
The first sum uses 
\eqref{eq:NonServingActivity}; the second uses
activity overlap between co-serving transmitters \eqref{eq:ConditionalTransmitterActivity}. The resulting \textit{signal-to-interference-plus-noise-ratio} (SINR) of the link $(\vb{s}{-}\vb{y})$ is
\begin{equation}
\begin{aligned}
\gamma^{(\vb s)}
(\vb y\mid\vb Y',\vb\Theta,\vb {a}^{(\vb s)})
=
\frac{P_{\vb s}|\vb h_{\vb s,\vb y}^{\mathsf H}
\vb w_{\vb s,\vb y}|^2}
{\overline{\mathcal I}_{\vb s}
(\vb y\mid\vb Y',\vb\Theta,\vb {a}^{(\vb s)})+\sigma^2}.
\end{aligned}
\label{eq:MeanActivitySINR}
\end{equation}
Averaging over fading and interfering scheduled locations
gives the ergodic peak rate  at location $\vb{y}$
\begin{equation}
\begin{aligned}
C^{(\vb s)}(\vb y{\mid}\vb\Theta,\vb {a}^{(\vb s)}){=}\eta_{\mathrm{DL}}W\,
\mathbb E_{\vb h,\vb Y'}\Bigl[\log_2\!\left(1{+}\gamma^{(\vb s)}
(\vb y{\mid}\vb Y',\vb\Theta,\vb {a}^{(\vb s)})\right)\Bigr].
\end{aligned}
\label{eq:ErgodicPeakRate}
\end{equation}
Where $\eta_{\text{DL}}$ is the DL efficiency. Channels  are updated per fading
realization at sampled UE locations, see
\cite{Bjornson2016MaximalSE} for spatial averaging.
The tagged location $\vb y$ is fixed, and $C^{(\vb s)}(\vb y\mid\vb\Theta,\vb {a}^{(\vb s)})$
is its scheduled rate before PS sharing
(see Section~\ref{sec:QueueingModel}).

At fixed $\vb\Theta$ and for identical channel/location draws, setting
$a_{\vb s'\mid\vb s}=a^{+}_{\vb s'\mid\vb s}(\vb\Theta)$
gives the lower SINR and rate bounds
$\gamma_-^{(\vb s)}$ and $C_-^{(\vb s)}$;
setting
$a_{\vb s'\mid\vb s}=a^{-}_{\vb s'\mid\vb s}(\vb\Theta)$
gives the upper bounds
$\gamma_+^{(\vb s)}$ and $C_+^{(\vb s)}$.  The marginal choice $a^\mathrm{ind}_{\vb s'\mid\vb s}=\Theta^{(\vb s')}$
is also considered to assess the
effect of neglecting activity dependence.
\section{User performance and splitting optimization}
\label{sec:QueueingModel}
The previous section modeled the achieved rates knowing the physical layer parameters and the activities of the different transmitters. We now develop the cross-layer queuing model that allows assessing the user performance and optimizing the traffic allocation scheme.
\subsection{Queue Load}
\label{subsec:QueuePerformance}

Since transmission time is shared equally, $N^{(\vb s)}$
evolves as the number of customers in an M/G/1 PS queue
\cite{Bonald2004}. Requests in $\mathcal R(\vb s)$
arrive at rate $\lambda_{\mathrm d}|\mathcal R(\vb s)|$.
For given peak rates, a stable queue has infinitesimal load contribution
\begin{equation}
d\Theta^{(\vb s)}
=\frac{\mathbb E[F_{\vb s,\vb y}]\lambda_{\mathrm d}d\vb y}
{C^{(\vb s)}(\vb y\mid\vb\Theta,\vb {a}^{(\vb s)})}\,.
\label{eq:SpatialActivityContribution}
\end{equation}
This is the share of transmitter time occupied by
requests originating in an infinitesimal area $d\vb y$.

Let $\mathcal D(\vb s)\subseteq\mathcal R(\vb s)$ denote
the region in which files may be shared with other
transmitters. The number of file bits assigned to $\vb s$ is
$F_{\vb s,\vb y}=\beta_{\vb s,\vb y}F$ within
$\mathcal D(\vb s)$ and $F_{\vb s,\vb y}=F$ in
$\mathcal R(\vb s)\setminus\mathcal D(\vb s)$.
Integration gives the total load of transmitter $\vb{s}$
\begin{equation}
\begin{aligned}
\Theta^{(\vb s)}
{=}\overbrace{\underbrace{\lambda_{\mathrm d}\overline F}_{\rho_{\mathrm d}}
\left[\int\limits_{\mathcal D(\vb s)}
\frac{\beta_{\vb s,\vb y}}
{C^{(\vb s)}(\vb y{\mid}\vb\Theta,\vb {a}^{(\vb s)})}\,d\vb y
\hspace{-0.1cm}+\hspace{-0.6
cm}\int\limits_{\mathcal R(\vb s)\setminus\mathcal D(\vb s)} \hspace{-0.4cm}
\frac{d\vb y}
{C^{(\vb s)}(\vb y{\mid}\vb\Theta,\vb {a}^{(\vb s)})}\right].}^{f_{\vb{s}}(\vb{\Theta})}
\end{aligned}
\label{eq:TransmitterOfferedLoad}
\end{equation}
The right-hand side of \eqref{eq:TransmitterOfferedLoad}
defines $f_{\vb s}(\vb\Theta)$ as the load of
transmitter $\vb s$: the ratio of its mean assigned
traffic demand to its traffic-weighted harmonic mean
peak rate, both in Mbit/s \cite{Bonald2004}. Thus,
$\Theta^{(\vb s)}{=}f_{\vb s}(\vb\Theta)$ for all
$\vb s{\in}\mathcal T$.

An I-TRP transmits only subfiles allocated
to it jointly with a BS, so
$\mathcal D(\vb z)=\mathcal R(\vb z)$ and
$\mathcal R(\vb z)\setminus\mathcal D(\vb z)=\varnothing$;
the second integral vanishes. For a BS, it covers
whole files outside $\mathcal D(\vb x)$, where no I-TRP is selected
to share delivery.\footnote{For a BS $\vb x$,
$\mathcal D(\vb x)=\mathcal V(\vb x)\cap
\bigcup_{\vb z\in\mathcal A\cap\partial\mathcal V(\vb x)}
\mathcal R(\vb z)$, where $\partial \mathcal{V}(\vb{x})$ is the cell border}
Without I-TRP allocation, BS fractions equal one and I-TRP
fractions equal zero, recovering the BS-only load.
If I-TRP admission is disabled, the sharing region is empty.

\subsection{PHY--MAC Equilibrium}
\label{subsec:PHYMACCoupling}

For fixed splitting fractions gathered in $\vb\beta{=}[\beta_{\vb s,\vb y}]$,
\eqref{eq:TransmitterOfferedLoad} couples transmitter activities
$\vb\Theta{=}[\Theta^{(\vb s)}]$ through interference and
transmission rates, yielding a load-coupling fixed-point whose convergence and solution uniqueness is discussed in
\cite{Siomina2012}, we thus solve the load fixed-point equation as in \cite{Merah2026Pruning}
\begin{equation}
\Theta^{(\vb s),*}
=\min\{1-\varepsilon,f_{\vb s}(\vb\Theta^*)\},
\label{eq:PHYMACFixedPoint}
\end{equation}
where $\varepsilon{>}0$ provides a small numerical
safety margin below the unit-load stability limit of the queue.
At a stable equilibrium, the queue load is
$\rho^{(\vb s)}(\vb\beta)=\Theta^{(\vb s),*}{<}1$,
and the steady-state queue-count
at $\vb s$ has a geometric pmf
\cite{Bonald2004,Blaszczyszyn2014Throughput}:
\begin{equation}
\pi_n^{(\vb s)}
=\big(1-\rho^{(\vb s)}(\vb\beta)\bigr)
\rho^{(\vb s)}(\vb\beta)^n,
\qquad n\geq0.
\label{eq:GeometricQueueDistribution}
\end{equation}
This closes the PHY-MAC coupling between queue activity,
interference, and transmission rates.

\subsection{Effective File Delivery Rate}
\label{subsec:EffectiveFileRate}

At a stable equilibrium,
$\vb\rho(\vb\beta)
=[\rho^{(\vb s)}(\vb\beta)]_{\vb s\in\mathcal T}$
gathers the transmitter loads. Let $T_{\vb s,\vb y}$
denote a positive-fraction subfile's sojourn time,
from arrival to completed delivery. The PS queue result
and Little's law \cite{Bonald2004} give
\begin{equation}
\begin{aligned}
\overline T_{\vb s,\vb y}
=\mathbb E[T_{\vb s,\vb y}]
=\frac{\beta_{\vb s,\vb y}\overline F}
{[1-\rho^{(\vb s)}(\vb\beta)]
C^{(\vb s)}(\vb y\mid\vb\rho(\vb\beta),
\vb{a}^{(\vb s),*})}.
\end{aligned}
\label{eq:MeanSubfileDelay}
\end{equation}
Here $\vb {a}^{(\vb s),*}$ contains the co-serving
activity coefficients at equilibrium. Denoting the
corresponding peak rate as $C^{(\vb s)}(\vb y)$,
the effective link rate is
\begin{equation}
\begin{aligned}
R_{\vb s,\vb y}(\vb\beta)
&=\frac{\beta_{\vb s,\vb y}\overline F}
{\overline T_{\vb s,\vb y}}
=[1-\rho^{(\vb s)}(\vb\beta)]C^{(\vb s)}(\vb y),
\end{aligned}
\label{eq:EffectiveLinkRate}
\end{equation}
A file completes when its last subfile finishes:
$T_{\vb y}
=\max_{\vb s\in\mathcal T_{\vb y}}T_{\vb s,\vb y}$.
The file delivery rate, corresponding to the effective user throughput, is
$R_{\vb y}^{\mathrm{file}}
={\overline F}/{\overline T_{\vb y}}$, with 
$\overline T_{\vb y}=\mathbb E[T_{\vb y}]$.
\begin{proposition}
As the mean of a maximum generally differs from the maximum of the means,
$R_{\vb y}^{\mathrm{file}}$ can be enclosed as
\begin{equation}
\begin{aligned}
\underbrace{\left[
\max_{\vb s\in\mathcal T_{\vb y}}
\frac{\beta_{\vb s,\vb y}}{C^{(\vb s)}(\vb y)}
{+}\sum_{\vb s\in\mathcal T_{\vb y}}
\frac{\beta_{\vb s,\vb y}\rho^{(\vb s)}(\vb\beta)}
{R_{\vb s,\vb y}(\vb\beta)}
\right]^{-1}}_{R^{-}_{\vb y}(\vb \beta)}\hspace{-0.4cm}
\leq R_{\vb y}^{\mathrm{file}}
\leq\underbrace{
\min_{\vb s\in\mathcal T_{\vb y}^{+}}
\frac{R_{\vb s,\vb y}(\vb\beta)}
{\beta_{\vb s,\vb y}}}_{R^{+}_{\vb y}(\vb \beta)}.
\end{aligned}
\label{eq:EffectiveFileRateBounds}
\end{equation}
\end{proposition}
\begin{proof}
See Appendix~\ref{app:FileRateBounds}.
\end{proof}
These bounds exploit the parent-file size.
For an unassisted UE, both are equal to the throughput offered by its BS.

\subsection{Traffic-Aware File Splitting}
\label{sec:TrafficSplitting}

The performance model derived above takes as input the fractions $\vb\beta$ for file splitting. Traffic allocation is an important engineering parameter that determines the performance gains from adding I-TRPs. For the optimization of $\vb \beta$, we consider in this study a low-complexity scheme where each UE may be assisted by at most one
I-TRP, using a common ratio
${\beta}{\in}[0,1]$. The selected I-TRP links form a subgraph
of $\mathcal G$, with binary entries
$b_{\vb z,\vb y}\leq c_{\vb z,\vb y}$ and
$\sum_{\vb z\in\mathcal A}b_{\vb z,\vb y}{\leq}1$.
For a UE $\vb y{\in}\mathcal V(\vb x)$
assisted by $\vb z$, we set
\begin{equation}
\beta_{\vb x,\vb y}=\beta,\qquad
\beta_{\vb z,\vb y}=1-\beta.
\label{eq:CommonSplittingPolicy}
\end{equation}
When a UE is within the overlapping
coverage of two I-TRPs, it selects one of them at random.  

We select $\beta$ to maximize
cell-edge rate, measured by the fifth percentile
of the effective user-throughput distribution obtained from its cumulative distribution function (CDF) $\overline F_R(r;\beta)$. Therefore, we evaluate
\begin{equation}
\beta^*\in\arg\max_{\beta\in[0,1]}
\overline F_R^{-1}(\delta;\beta),
\label{eq:ScalarSplittingOptimization}
\end{equation}
with $\delta{=}0.05$. The averaged user-throughput-CDF is
\begin{equation}
\overline F_R(r;\beta)
=\mathbb E\left[
\frac{1}{|\mathcal U|}
\textstyle\sum_{\vb y\in\mathcal U}
\ind{\{R_{\vb y}^{\mathrm{file}}(\beta)\leq r\}}
\right].
\label{eq:AveragedThroughputCDF}
\end{equation}
The expectation in \eqref{eq:AveragedThroughputCDF} averages over BS/I-TRP PPP deployment realizations,
UE PPP realizations, and shadowing. 

\section{Simulation results}
\label{sec:Evaluation}

\subsection{Simulation setup}
\label{subsec:SimulationSetup}
\begin{figure}[!t]
\centering
\includegraphics[width=0.7\columnwidth, trim=8 2 0 7.5, clip, keepaspectratio]{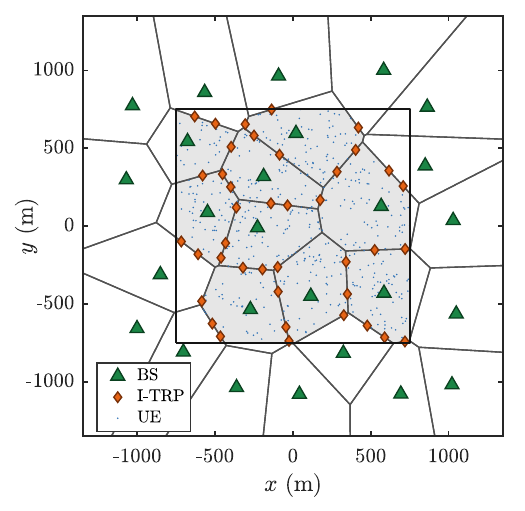}
\vspace{-5mm}
\caption{A realization of a BS/I-TRP deployment and UE locations.}
\label{fig:SimulatedDeployment}
\end{figure}

We simulate traffic in a urban macro environment over
$\mathcal S{=}[{-}750,750]^2$~m$^2$ (see Fig.~\ref{fig:SimulatedDeployment}).
BS layouts have target density
$\lambda_{\mathrm{BS}}{=}3.31$~BS/km$^2$,
giving an average inter-site distance of $550$~m.
To mitigate edge effects, we include a mean exterior
interference correction using the Campbell-theorem-based
treatment as in \cite[Eq.~(19)]{Merah2026Pruning}.
Candidate I-TRP positions follow an edge PPP with intensity
$\lambda_{\mathrm{I-TRP}}{=}0.0141$~m$^{-1}$.
A minimum spacing of $100$~m yields
an average number of 2 I-TRPs per edge; their coverage radius is
$r_{\mathrm{I-TRP}}{=}80$~m.

BSs and I-TRPs use
$M_{\vb x}{=}16{\times}4$ and
$M_{\vb z}{=}4{\times}2$ respectively.
Their radiated powers are $P_{\vb x}{=}20$~W and
$P_{\vb z}{=}0.5$~W, with BS/I-TRP/UE heights
of $50$/$10$/$1.5$~m.
We use $W{=}100$~MHz, $f_{\mathrm c}{=}3.5$~GHz, $\eta_{\text{DL}}{=}0.7$,
noise power $\sigma^2{=}{-}94.46$~dBm, 
The path-loss model uses exponent $\nu{=}3$
and reference gains in dB
$\Upsilon_{\vb x}(f_{\mathrm c})
{=}{-}32.5{-}20\log_{10}(f_{\mathrm c}/1\,\mathrm{GHz})$
and
$\Upsilon_{\vb z}(f_{\mathrm c})
{=}{-}26.5{-}20\log_{10}(f_{\mathrm c}/1\,\mathrm{GHz})$.
Shadowing has standard deviation $4$~dB and correlation
distance $10$~m.

Spatially correlated fast fading uses $L_{P}{=}30$ scattering rays
and a Laplacian cluster power angular spectrum
\cite[Sec.~7.7.1]{3GPP38901}.
The azimuth/elevation spreads are
$(\sigma_{\theta,\vb x},\sigma_{\varphi,\vb x})
=(20^\circ,5^\circ)$ for BSs and
$(\sigma_{\theta,\vb z},\sigma_{\varphi,\vb z})
=(30^\circ,8^\circ)$ for I-TRPs.
We use UMa LoS probabilities; the LoS Rician factor
$K_{\mathrm R}$ in dB has mean $4$ and standard deviation
$2$/$4$ for BSs/I-TRPs.
we assume perfect CSI and use the maximum-ratio precoder $\vb w_{\vb s,\vb y}{=}\vb h_{\vb s,\vb y}/\|\vb h_{\vb s,\vb y}\|_2$.

For traffic, the demand density is $\rho_{\mathrm{d}}{=}220$ Mbit/s/km$^2$, with file mean size  
$\Bar{F}{=}10$ Mbits and UE density of $\lambda_{\text{UE}}{=}180$ UE/km$^2$.
Results are averaged over $30$ BS deployments,
$100$ UE realizations per deployment, $50$ shadowing
realizations per UE realization, and $500$ fast fading realizations per shadowing realization.
We sweep $\beta_k{=}k/40$, $k{=}0,\ldots,40$,
and optimize the quantile bounds
$R^{\delta,\pm}(\beta)
{=}\overline F_{R^\pm}^{-1}(\delta;\beta)$,
with $\delta{=}0.05$.

\subsection{Results and discussion}
\label{subsec:ResultsDiscussion}

\begin{figure}[!t]
\centering
\includegraphics[width=0.87\columnwidth,
trim=0 3 0 1.5,clip,keepaspectratio]{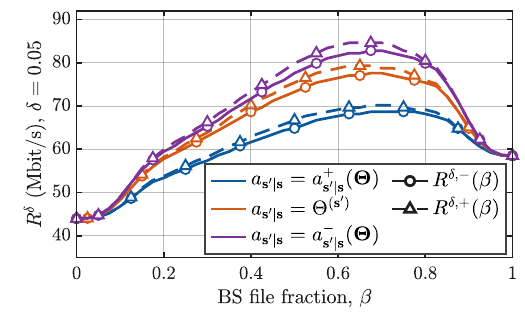}
\vspace{-0.6cm}
\caption{Fifth-percentile file-throughput bounds versus
the BS file fraction $\beta$. Solid lines with circles:
$R^{\delta,-}$; dashed lines with triangles:
$R^{\delta,+}$.}
\label{fig:SplittingThroughputSearch}
\end{figure}

Fig.~\ref{fig:SplittingThroughputSearch} shows
fifth-percentile throughput bounds $F_{R^{\pm}}^{-1}(\delta;\beta)$ for all
conditional-activity cases: $a_{\vb{s}|\vb s}^{-} (\vb \Theta), a_{\vb{s}|\vb s}^{+} (\vb \Theta) $ and $a^{\mathrm{ind}}_{\vb s'\mid\vb s}$. Each pair follows from
\eqref{eq:EffectiveFileRateBounds} and bounds the
quantile within its activity case.
At $\beta{=}0$, whole assisted files are assigned to
I-TRPs; $\beta{=}1$ recovers BS-only service.
Single-link delivery makes the rate bounds coincide
at both endpoints.
All curves favor $\beta^*{\simeq}0.65$.
For the upper, marginal, and lower activity cases,
the peak lower quantile improves by approximately
$58\%$, $77\%$, and $90\%$ over $\beta{=}0$
($43.6$~Mbit/s), and $18\%$, $32\%$, and $42\%$
over BS-only operation ($58.5$~Mbit/s), respectively.
I-TRPs complement BS beamforming with parallel,
short-range cell-edge service.
Compared with whole-file delivery at $\beta{=}0$,
splitting distributes service demand across the same
BSs and I-TRPs for parallel subfile delivery. Increasing the BS share initially balances service
demands by relieving I-TRP queues; beyond the optimum,
reduced BS offloading limits this benefit.
Near the maximum, the fifth-percentile bounds are
$1$--$2$~Mbit/s apart, tightly bounding cell-edge
throughput in each case.
Both activity bounds and the marginal approximation
favor the same splitting region, supporting  intermediate allocation.

\begin{figure}[!t]
\centering
\includegraphics[width=0.78\columnwidth]{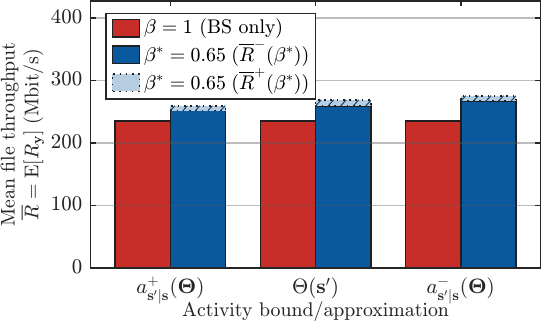}
\vspace{-0.4cm}
\caption{Mean user-throughput bounds at $\beta^*{=}0.65$
versus BS-only service ($\beta{=}1$). Hatched extensions
reach the upper mean bound.}
\label{fig:MeanFileThroughput}
\end{figure}

Fig.~\ref{fig:MeanFileThroughput} checks mean user
throughput. Averaging \eqref{eq:EffectiveFileRateBounds}
over UE locations, BS/I-TRP deployments, and shadowing, while also bounding $\overline R(\beta){=}
\mathbb E[R_{\vb y}^{\mathrm{file}}(\beta)]$
by $\overline R^{\pm}(\beta){=}
\mathbb E[R_{\vb y}^{\pm}(\beta)]$.
At $\beta^*{\simeq}0.65$, the lower mean bounds improve by
approximately $6\%$-$10\%$ over BS-only service.
Thus, improved cell-edge throughput is accompanied
by modest mean-throughput gains, meaning it does not sacrifice
average-user performance.
\section{Conclusion and Future Work}
\label{sec:Conclusion}

We developed a cross-layer model connecting BS/I-TRP
file splitting, conditional activity, and PS queuing
through load-dependent interference. Effective file-rate bounds allow a scalar
search for the splitting ratio.
In the considered scenario, intermediate splitting
improves cell-edge throughput  without compromising mean-user experience in all cases.
Further work will refine joint-activity modeling and
consider UE-dependent splitting and I-TRP
placement optimization.

    \subsubsection*{Acknowledgments} This work was supported by the Sustainable 6G Chair at CentraleSupélec, funded by Orange and by the France 2030 - INTENTION-6G project.

\appendices
\section{Bounds on the Effective File Rate}
\label{app:FileRateBounds}

Fix the splitting fractions, equilibrium loads, and
peak rates. All sums and extrema below concern
$\vb s\in\mathcal T_{\vb y}$.
Write
$T_{\vb s,\vb y}=B_{\vb s,\vb y}+D_{\vb s,\vb y}$,
where
$B_{\vb s,\vb y}
=\beta_{\vb s,\vb y}F/C^{(\vb s)}(\vb y)$
is the transmission time without PS sharing and
$D_{\vb s,\vb y}\geq0$ is the additional delay.
Equations~\eqref{eq:MeanSubfileDelay}-\eqref{eq:EffectiveLinkRate}
give
\begin{equation}
\mathbb E[D_{\vb s,\vb y}]
=\frac{\beta_{\vb s,\vb y}\overline F
\rho^{(\vb s)}(\vb\beta)}
{R_{\vb s,\vb y}(\vb\beta)}.
\label{eq:MeanExcessSubfileDelay}
\end{equation}
Since
$\max_{\vb s}T_{\vb s,\vb y}
\leq\max_{\vb s}B_{\vb s,\vb y}
+\sum_{\vb s}D_{\vb s,\vb y}.
$
The common parent size implies
$\max_{\vb s}B_{\vb s,\vb y}
=F\max_{\vb s}\beta_{\vb s,\vb y}/C^{(\vb s)}(\vb y)$.
Taking expectations, and also using
$\overline T_{\vb y}\geq
\max_{\vb s}\overline T_{\vb s,\vb y}$, yields
\begin{equation}
\begin{aligned}
\overline F\max_{\vb s}
\frac{\beta_{\vb s,\vb y}}
{R_{\vb s,\vb y}(\vb\beta)}
&\leq\overline T_{\vb y}
\leq\overline F\left[
\max_{\vb s}
\frac{\beta_{\vb s,\vb y}}{C^{(\vb s)}(\vb y)}
+\sum_{\vb s}
\frac{\beta_{\vb s,\vb y}\rho^{(\vb s)}(\vb\beta)}
{R_{\vb s,\vb y}(\vb\beta)}
\right].
\end{aligned}
\label{eq:MeanFileCompletionTimeBounds}
\end{equation}
Inverting proves \eqref{eq:EffectiveFileRateBounds}. No independence assumption is needed.
\section{Conditional Activity Bounds}
\label{app:ConditionalActivityBound}

Fix the geometry, splitting policy, and peak rates,
with $\Theta^{(\vb s)},\Theta^{(\vb s')}\in(0,1)$.
The arrival rate of positive-fraction subfiles at $\vb s$ is
$\Lambda_{\vb s}=\lambda_{\mathrm d}
\int_{\mathcal R(\vb s)}
\ind{\{\beta_{\vb s,\vb y}>0\}}\,d\vb y$,
and similarly for $\vb s'$.
Private and common requests form independent Poisson
streams, with common rate
$0\leq c\leq\min(\Lambda_{\vb s},\Lambda_{\vb s'})$.
In the Markov approximation, arrivals activate idle
transmitters, while a busy transmitter $\vb s$ becomes
idle at constant rate $\mu_{\vb s}$.
These busy-to-idle transitions occur independently
across transmitters. Stationary balance gives:
\begin{equation}
\underbrace{\Lambda_{\vb s}(1-\Theta^{(\vb s)})}
_{\text{OFF-to-ON flow}}
=
\underbrace{\mu_{\vb s}\Theta^{(\vb s)}}
_{\text{ON-to-OFF flow}}.
\label{eq:MarginalActivityBalance}
\end{equation}
Thus $\mu_{\vb s}
=\Lambda_{\vb s}(1-\Theta^{(\vb s)})/\Theta^{(\vb s)}$,
and similarly for $\vb s'$. Let $J=\mathbb P(\delta^{(\vb s)}=1,\delta^{(\vb s')}=1)$.
State $(1,1)$ is entered from $(1,0)$,
$(0,1)$, and $(0,0)$ at rates $\Lambda_{\vb s'}$,
$\Lambda_{\vb s}$, and $c$, respectively, and left
at rate $\mu_{\vb s}+\mu_{\vb s'}$.
Stationary balance
\cite[Sec.~3.5, p.~117]{Norris1997} gives
\begin{equation}
\begin{aligned}
(\mu_{\vb s}+\mu_{\vb s'})J
&=\Lambda_{\vb s'}(\Theta^{(\vb s)}-J)
+\Lambda_{\vb s}(\Theta^{(\vb s')}-J)\\
&\quad+c(1-\Theta^{(\vb s)}-\Theta^{(\vb s')}+J).
\end{aligned}
\label{eq:JointActivityBalance}
\end{equation}
Using \eqref{eq:MarginalActivityBalance}, define
$D{=}\Lambda_{\vb s}/\Theta^{(\vb s)}
+\Lambda_{\vb s'}/\Theta^{(\vb s')}>c$.
Solving \eqref{eq:JointActivityBalance} for $J$ and using
$a_{\vb s'\mid\vb s}=J/\Theta^{(\vb s)}$ yields
\begin{equation}
a_{\vb s'\mid\vb s}
=\Theta^{(\vb s')}
+\frac{c(1-\Theta^{(\vb s)})(1-\Theta^{(\vb s')})}
{\Theta^{(\vb s)}(D-c)}.
\label{eq:JointMarkovActivity}
\end{equation}

For the lower bound, the correction term in
\eqref{eq:JointMarkovActivity} is nonnegative:
$c\geq0$, both activities lie in $(0,1)$, and $D>c$.
Multiplying by the positive factor
$\Theta^{(\vb s')}(1-\Theta^{(\vb s)})
+2\Theta^{(\vb s)}$, expanding the first term,
and discarding the nonnegative correction gives
\[
\begin{aligned}
&\bigl[\Theta^{(\vb s')}(1-\Theta^{(\vb s)})
+2\Theta^{(\vb s)}\bigr]a_{\vb s'\mid\vb s}\\
&\quad\geq
[\Theta^{(\vb s')}]^2(1-\Theta^{(\vb s)})
+2\Theta^{(\vb s)}\Theta^{(\vb s')}\\
&\quad\geq
[\Theta^{(\vb s')}]^2(1-\Theta^{(\vb s)}).
\end{aligned}
\]
Dividing by the same positive factor establishes
\begin{equation}
a_{\vb s'\mid\vb s}
\geq
\frac{[\Theta^{(\vb s')}]^2(1-\Theta^{(\vb s)})}
{\Theta^{(\vb s')}(1-\Theta^{(\vb s)})
+2\Theta^{(\vb s)}}
=a^{-}_{\vb s'\mid\vb s}(\vb\Theta).
\label{eq:LowerActivityProof}
\end{equation}

For fixed activities and total arrival rates, $c/(D-c)$
increases with $c$, since its derivative is
$D/(D-c)^2>0$.
Replacing $c$ by $m=\min(\Lambda_{\vb s},\Lambda_{\vb s'})$
in \eqref{eq:JointMarkovActivity} gives
\[
a_{\vb s'\mid\vb s}
\leq
\Theta^{(\vb s')}
+\frac{m(1-\Theta^{(\vb s)})(1-\Theta^{(\vb s')})}
{\Theta^{(\vb s)}(D-m)}
=U_t(\vb\Theta).
\]
Write $t=\Lambda_{\vb s'}/\Lambda_{\vb s}$.
If $t\leq1$, the common request rate is limited by
$\vb s'$, so $m=\Lambda_{\vb s'}=t\Lambda_{\vb s}$;
if $t>1$, it is limited by $\vb s$, so
$m=\Lambda_{\vb s}$.
Substituting these values yields
\begin{equation}
U_t(\vb\Theta)=
\begin{cases}
\displaystyle
\frac{\Theta^{(\vb s')}
[\Theta^{(\vb s')}+t(1-\Theta^{(\vb s')})]}
{\Theta^{(\vb s')}+
t\Theta^{(\vb s)}(1-\Theta^{(\vb s')})},
& t\leq1,\\[3mm]
\displaystyle
\frac{\Theta^{(\vb s')}
[(1-\Theta^{(\vb s)})+t\Theta^{(\vb s)}]}
{\Theta^{(\vb s')}(1-\Theta^{(\vb s)})
+t\Theta^{(\vb s)}},
& t>1.
\end{cases}
\label{eq:MarkovActivityUpper}
\end{equation}
This proves \eqref{eq:ConditionalActivityBounds}
under the stated activity approximation.

\end{document}